\documentclass[showpacs,twocolumn,preprintnumbers,showkeys,superscriptaddress,amsmath,amssymb,nofootinbib]{revtex4-1}
\usepackage{color}
\usepackage{amsmath}
\usepackage{amssymb}
\usepackage[utf8]{inputenc}
\usepackage{amsfonts}
\usepackage{bm}
\usepackage{bbold}
\usepackage{graphics}
\usepackage{graphicx}

\newcommand{\be}{\begin{equation}}
\newcommand{\ee}{\end{equation}}
\newcommand{\ba}{\begin{eqnarray}}
\newcommand{\ea}{\end{eqnarray}}

\def\ni{\noindent}

\begin{document}
%
%\linenumbers
%
%\begin{center}

\title{\Large A Note on the Material Properties of the Vacuum in Inverse Electrodynamics}

%\bigskip
%\bigskip

\author{Patricio Gaete} \email{patricio.gaete@usm.cl}
\affiliation{Departamento de F\'{i}sica and Centro Cient\'{i}fico-Tecnol\'ogico de Valpara\'{i}so-CCTVal,
Universidad T\'{e}cnica Federico Santa Mar\'{i}a, Valpara\'{i}so, Chile}

\author{J. A. Helay\"el-Neto}\email{helayel@cbpf.br}
\affiliation{Centro Brasileiro de Pesquisas F\'isicas, Rua Dr. Xavier Sigaud
150, Urca, Rio de Janeiro, Brasil, CEP 22290-180}

%%%%%%%%%%%%%%%%%%%%%%%%%%%%%%%%%%%%%%%%%%

\date{\today}

\begin{abstract}
\ni
We investigate the impact of nonlinearities on the quantum vacuum. To do this, we consider inverse electrodynamics by examining two phenomena: Cherenkov radiation and the Casimir effect. Our analysis shows that the modified vacuum medium through which a charged particle travels influences electromagnetic radiation, producing a profile similar to that associated with the Cherenkov effect. We then examine the Casimir effect by calculating how the plates alter the electromagnetic field’s zero-point energy and deriving the Casimir force, including nonlinear effects. It should be noted that the new quantum vacuum behaves like a material medium; accordingly, the refractive index appears in the final expressions for both Cherenkov radiation and the Casimir force.

\end{abstract}

%\pacs{11.15.-q; 11.10.Ef; 11.15.Ex}

\maketitle

\pagestyle{myheadings}
\markright{A Note on the Material Properties of the Vacuum in Inverse Electrodynamics}

%%%%%%%%%%%%%%%%%%%%%%%%%%%%%%%%%%%%%%%%%%%%%%%%%%%%%%%%%%%%%%%%%%%%%%%%%%%%%%%%%%%%%%%%%%%%%%%%%%%%%%%%%%%%%%%%%%%%%%%%%%%%%%%%%%%%%%%%%%%%%%%%%%%%%%%%%%%%%%%%%%%%%%%%%%%%%%%%%%%%%%%%%%%%%%
%\newpage

\section{Introduction}

Vacuum polarization in quantum electrodynamics (QED), which arises from the polarization of virtual electron-positron pairs and gives rise to nonlinear interactions between electromagnetic fields, has remained a compelling subject of research since its discovery \cite{Euler, Adler, Costantini, Biswas, Tommasini, Ferrando}. In this context, photon–photon scattering is a remarkable phenomenon with significant implications, such as vacuum birefringence and vacuum dichroism, and has attracted renewed interest from several perspectives. Despite considerable progress, experimental confirmation of this prediction remains elusive \cite{Bamber, Burke, Pike}.
It is noteworthy that the ATLAS and CMS collaborations at the Large Hadron Collider (LHC) recently reported the production of high-energy gamma-ray pairs through virtual gamma-gamma scattering in ultraperipheral Pb-Pb collisions \cite{ATLAS, CMS}. Although these findings are very important, as stated in \cite{Robertson}, no changes have been observed in the optical properties of the vacuum.
Moreover, the advent of laser facilities has prompted exciting proposals to study quantum vacuum nonlinearities \cite{Battesti, Ataman}. One promising experiment is the DeLLight project \cite{Robertson}, which takes advantage of refractive-index changes induced by nonlinear electrodynamics.

In this context, we also recall another QED effect: cavities influence the ground-state energy of the electromagnetic field, that is, the energy of the electromagnetic vacuum. This phenomenon, known as the Casimir effect \cite{Casimir}, is one of several phenomena attributed to the quantum vacuum. We note in passing that, unlike the classical vacuum, which is regarded as empty space, the quantum vacuum behaves like a material medium. Thus, the quantum vacuum is understood to respond to external influences, such as metal plates (as in the Casimir effect) and electromagnetic fields (as in the Cherenkov effect).

Based on these observations, we aim to explore two effects of the quantum vacuum for this new nonlinear electrodynamics (inverse electrodynamics), that is, Cherenkov radiation and the Casimir effect. For electromagnetic radiation, we examine
the electromagnetic radiation of a moving charge when interacting with this new material medium. We will then calculate the radiated energy using the standard Poynting vector approach. In the case of the Casimir effect, we will calculate the change in the zero-point energy of the electromagnetic field resulting from the presence of the plates.

The paper is organized as follows. Section 2 introduces the model under consideration and presents the dispersion relations and refractive indices. We then discuss the electromagnetic radiation, and show that the radiation obtained
is similar to that of the Cherenkov effect. Section 3 examines the change in the zero-point energy of the electromagnetic field due to the presence of the plates. In this context, we derive the Casimir force including the effects of nonlinearities. Finally, Section 4 presents the concluding remarks.

In our conventions, the signature of the metric is ($+1,-1,-1,-1$).

\section{Electromagnetic radiation}
\label{sec2}
As already expressed, we now examine the electromagnetic radiation emitted by a moving charged particle as it propagates through a medium governed by inverse electrodynamics. We begin our analysis with a brief description of inverse electrodynamics, recalling that the theory is characterized by the following Lagrangian density \cite{inversa}:
\begin{equation}
{\cal L} =  - {\cal F}\left\{ {1 + \lambda {{\left( {\frac{{{\Lambda ^4}}}{{2{\cal F}}}} \right)}^{2\delta }}} \right\}, \label{NL01}
\end{equation}
where ${\cal F} = \frac{1}{4}{F_{\mu \nu }}{F^{\mu \nu }}$. We also recall that the constant $\Lambda$ has $mass$ dimension in natural units, whereas $\lambda$
is dimensionless, and $\delta=1,2,3,....$. Furthermore, we note that the mass scale, $M$, determined by the $\Lambda$-parameter, characterizes a regime in which nonlinear effects in the electromagnetic field become significant.

As explained in \cite{ inversa}, the present electrodynamics can be linearized by decomposing the $A_{\mu}$-field into a classical background and a photonic field $a_{\mu}$. In this case, the tensor $F_{\mu\nu}$ can be expressed as ${F_{\mu \nu }} = {f_{\mu \nu }} + {F_{0\mu \nu }}$, where ${f^{\mu \nu }} = {\partial ^\mu }{a^\nu } - {\partial ^\nu }{a^\mu } = \left( { - {e^i}, - {\varepsilon ^{ijk}}{b^k}} \right)$, while $F_0^{\mu \nu } = {\partial ^\mu }A_0^\nu  - {\partial ^\nu }A_0^\mu  = \left( { - E_0^i, - {\varepsilon ^{ijk}}B_0^k} \right)$. Accordingly, the corresponding Maxwell equations are given by

\begin{eqnarray}
\nabla  \cdot {\bf d} = 4\pi {\rho _{ext}}, \,\,\,\,\,              \nabla  \cdot {\bf b} = 0, \nonumber\\
\\
\nabla  \times {\bf e} =  - \frac{1}{c}\frac{{\partial {\bf b}}}{{\partial t}}, \,\,\,\, \nabla  \times {\bf h} = \frac{1}{c}\frac{{\partial {\bf d}}}{{\partial t}} + \frac{{4\pi }}{c}{{\bf J}_{ext}},   \label{NL05}
\end{eqnarray}
where ${d_i} = {\varepsilon _{ij}}\,{e_j}$ with ${\varepsilon _{ij}} = \xi \,{\delta _{ij}}$, and $\xi  = 1 + \lambda \left( {1 - 2\delta } \right){\left({\frac{{\Lambda}^{4}}{{{\bf B}}_{0}^{2}}}\right)}^{{2}\delta}$.
Whereas ${h_i} = {\left( {{\mu ^{ - 1}}} \right)_{ij}}{b_j}$ with ${\left( {{\mu ^{ - 1}}} \right)_{ij}} = \xi \left( {{\delta _{ij}} + \frac{\chi }{\xi }\frac{{{B_{0i}}{B_{0j}}}}{{{\bf B}_0^2}}} \right)$ and $\chi  =  - 4\lambda \delta \left( {1 - 2\delta } \right){\left( {\frac{{{\Lambda ^4}}}{{{\bf B}_0^2}}} \right)^{2\delta }}$. It is also important to observe that in the previous equations we have selected a purely magnetic background.

Before we proceed further, we shall pause to ascertain that the equations of motion above can also be derived using the formalism introduced earlier \cite{PRD, JPA}. Indeed, following the aforementioned prescription of decomposing the field into a classical background and a photonic field, the Lagrangian density (\ref{NL01}) can be expressed to second order in the propagating gauge field as follows:
\begin{equation}
{\cal L} = - \frac{1}{4}{{c}}_{1}{{f}}_{\mu\nu}^{2} - \frac{1}{4}{{c}}_{2}{{f}}_{\mu\nu}{\tilde{{f}}}^{\mu\nu} + \frac{1}{8}{{Q}}_{{{B}}\mu\nu\kappa\lambda}{{f}}^{\mu\nu}{{f}}^{\kappa\lambda},  \label{NL05a}
\end{equation}
where ${\tilde{{f}}}^{\mu\nu} = {1}\slash{2}\,{\varepsilon}_{\mu\nu\alpha\beta}{{f}}^{\alpha\beta}$. Besides ${{Q}}_{{{B}}\mu\nu\kappa\lambda}$ is given by
\begin{eqnarray}
{{Q}}_{{{B}}\mu\nu\kappa\lambda} &=& {{d}}_{1}{{F}}_{{{B}}\mu\nu}{{F}}_{{{B}}\kappa\lambda} + {{d}}_{2}{\tilde{{F}}}_{{{B}}\mu\nu}{\tilde{{F}}}_{{{B}}\kappa\lambda}+ {{d}}_{3}{{F}}_{{{B}}\mu\nu}{\tilde{{F}}}_{{{B}}\kappa\lambda}  \nonumber\\
&+& {{d}}_{3}{\tilde{{F}}}_{{{B}}\mu\nu}{{F}}_{{{B}}\kappa\lambda},  \label{NL05b}
\end{eqnarray}
while the coefficients $c_1,c_2, d_1,d_2,d_3$ are defined as
\begin{eqnarray}
{{c}}_{1} = {\left.{\frac{\partial{\cal {L}}}{\partial{\cal {F}}}}\right|}_{{{\bf B}}_{0}}, \, 
{{c}}_{2} = {\left.{\frac{\partial{\cal {L}}}{\partial{\cal {G}}}}\right|}_{{{\bf B}}_{0}}, \, 
{{d}}_{1} = {\left.{\frac{{\partial}^{2}\cal {L}}{\partial{\cal{F}}^{2}}}\right|}_{{{\bf B}}_{0}} \, 
\nonumber\\
{{d}}_{2} = {\left.{\frac{{\partial}^{2}\cal {L}}{\partial{\cal {G}}^{2}}}\right|}_{{\bf {B}}_{0}}, \, 
{{d}}_{3} = {\left.{\frac{{\partial}^{2}\cal {L}}{\partial{\cal {F}}\partial{\cal {G}}}}\right|}_{{\bf {B}}_{0}}, \label{NL05c}
\end{eqnarray}
with $
{\cal {G}} = {-}\raise0.7ex\hbox{${1}$}\!\!\left/{}\right.\!\!\lower0.7ex\hbox{${4}$}{{F}}_{\mu\nu}{\tilde{{F}}}^{\mu\nu}$.

We readly verify that equation (\ref{NL05a}) yields the following equations of motion:
\begin{equation}
{\partial}_{\nu}\left[{{{c}}_{1}{{f}}^{\mu\nu} - \frac{1}{2}{{d}}_{1}{{F}}_{{B}}^{\mu\nu}\left({{{F}}_{{{B}}\kappa\lambda}{{f}}^{\kappa\lambda}}\right)}\right] = 0.  \label{NL05d}
\end{equation}
In this way, one finds that the equations of motion derived from (\ref{NL05d}) are evidently similar to those in (\ref{NL05}). In this case, the coefficients $c_1$ and $d_1$ are given by
\begin{eqnarray}
{{c}}_{1} = {1} + \lambda\left({{1} - {2}\delta}\right){\left({\frac{{\Lambda}^{4}}{{{\bf B}}_{0}^{2}}}\right)}^{{2}\delta}, \,\,\,\, \nonumber\\
{{d}}_{1} =  4 \,\lambda\,\delta\left({{1} - {2}\delta}\right){\left({\frac{{\Lambda}^{4}}{{\bf {B}}_{0}^{2}}}\right)}^{{2}\delta}\frac{1}{{\bf {B}}_{0}^{2}}. \label{NL05e}
\end{eqnarray}
We thus find that 
\begin{equation}
{\varepsilon}_{{ij}} = {{c}}_{1}{\delta}_{{ij}}, \,\,\,  
{\left({{\mu}^{{-}{1}}}\right)}_{{ij}} = {{c}}_{1}\left({{\delta}_{{ij}}{-}\frac{{{d}}_{1}}{{{c}}_{1}}{ {B}}_{0{i}}{{B}}_{0\mathrm{j}}}\right), \label{NL05f}
\end{equation}
which are consistent with those calculated previously.

Continuing with our analysis, let us first note that ${\rho _{ext}}$ and ${{\bf J}_{ext}}$ denote the external charge and current densities, respectively, defined as follows: ${\rho _{ext}}\left( {t,{\bf x}} \right) = Q\,\delta \left( x \right)\delta \left( y \right)\delta \left( {z - {v}t} \right)$ and ${\bf J}_{ext}\left( {t,{\bf x}} \right) = Q\,{v}\,\delta \left( x \right)\delta \left( y \right)\delta \left( {z - {v}t} \right){\hat {\bf e}_z}$. For simplicity, we take the $z$-axis to be the direction of motion of the charged particle, with ${v}$ denoting its velocity. 

Secondly, it is straightforward to see that the preceding equations of motion may be rewritten as follows:
\begin{equation}
\left( {{\nabla ^2} - \frac{{\mathord{\buildrel{\lower3pt\hbox{$\scriptscriptstyle\leftrightarrow$}} 
\over \varepsilon } \mathord{\buildrel{\lower3pt\hbox{$\scriptscriptstyle\leftrightarrow$}} 
\over \mu } }}{{{c^2}}}\frac{{{\partial ^2}}}{{\partial {t^2}}}} \right){\bf e} = 4\pi {{\mathord{\buildrel{\lower3pt\hbox{$\scriptscriptstyle\leftrightarrow$}} 
\over \varepsilon } }^{ - 1}}\nabla {\rho _{ext}} + \frac{{4\pi }}{{{c^2}}}\mathord{\buildrel{\lower3pt\hbox{$\scriptscriptstyle\leftrightarrow$}} 
\over \mu } \frac{{\partial {{\bf J}_{ext}}}}{{\partial t}}, \\\label{NL10}
\end{equation}
and
\begin{equation}
\left( {{\nabla ^2} - \frac{{\mathord{\buildrel{\lower3pt\hbox{$\scriptscriptstyle\leftrightarrow$}} 
\over \varepsilon } \mathord{\buildrel{\lower3pt\hbox{$\scriptscriptstyle\leftrightarrow$}} 
\over \mu } }}{{{c^2}}}\frac{{{\partial ^2}}}{{\partial {t^2}}}} \right){\bf h} =  - \frac{{4\pi }}{c}\nabla  \times {{\bf J}_{ext}},  \label{NL11}
\end{equation}
where the tensors ${\mathord{\buildrel{\lower3pt\hbox{$\scriptscriptstyle\leftrightarrow$}} 
\over \varepsilon } }$ and ${\mathord{\buildrel{\lower3pt\hbox{$\scriptscriptstyle\leftrightarrow$}} 
\over \mu } }$ are given after Eq. (\ref{NL05}).

As discussed in \cite{PGaete}, we now perform a Fourier transform to momentum space:
\begin{equation}
f(t,{\bf x}) = \int {\frac{{d \omega {d^3}{\bf k}}}{{{{\left( {2\pi } \right)}^4}}}} {e^{ - i\,\omega t + i\,{\bf k} \cdot {\bf x}}}f\left( {\omega,{\bf k}} \right), \label{NL15}
\end{equation}
where $f$ represents the electric and magnetic fields. 

We thus find that Eqs. $(\ref{NL10})$ and $(\ref{NL11})$ become

\begin{equation}
{M_{ij}}{e_j} =  - i4\pi \mathord{\buildrel{\lower3pt\hbox{$\scriptscriptstyle\leftrightarrow$}} 
\over \varepsilon } _{ij}^{ - 1}{k_j}{\rho _{ext}} + i\frac{{4\pi }}{{{c^2}}}\omega {\mathord{\buildrel{\lower3pt\hbox{$\scriptscriptstyle\leftrightarrow$}} 
\over \mu } _{ij}}{J_j}, \label{NL20}
\end{equation}
and
\begin{equation}
{M_{ij}}{h_j} = i\frac{{4\pi }}{c}\left( {{\bf k} \times {\bf J}} \right)i, \label{NL25}
\end{equation}
where
\begin{equation}
{M_{ij}} = {{\bf k}^2}{\delta _{ij}} - \frac{{{\omega ^2}}}{{{c^2}}}{\left( {\mathord{\buildrel{\lower3pt\hbox{$\scriptscriptstyle\leftrightarrow$}} 
\over \varepsilon }  \cdot \mathord{\buildrel{\lower3pt\hbox{$\scriptscriptstyle\leftrightarrow$}} 
\over \mu } } \right)_{ij}}. \label{NL30}
\end{equation}

We accordingly express the electric and magnetic fields in the form
\begin{eqnarray}
{\bf e}\left( {\omega ,{\bf k}} \right) &=&  - \frac{{i4\pi }}{{\left( {{{\bf k}^2} - {{{\omega ^2}} \mathord{\left/
 {\vphantom {{{\omega ^2}} {{c^2}}}} \right.
 \kern-\nulldelimiterspace} {{c^2}}}} \right)}}\frac{1}{\xi }{k_x}\,{\rho _{ext}}\,{\bf {{\hat e}_x}}  \nonumber\\
 &-& \frac{{i4\pi }}{{\left( {{{\bf k}^2} - {{{\omega ^2}} \mathord{\left/
 {\vphantom {{{\omega ^2}} {{c^2}}}} \right.
 \kern-\nulldelimiterspace} {{c^2}}}} \right)}}\frac{1}{\xi }{k_y}\,{\rho _{ext}}\,{\bf {{\hat e}_y}} \nonumber\\
 &-& \frac{{i4\pi }}{{\left( {{k^2} - {{\xi A{\omega ^2}} \mathord{\left/
 {\vphantom {{\xi A{\omega ^2}} {{c^2}}}} \right.
 \kern-\nulldelimiterspace} {{c^2}}}} \right)}}\frac{1}{\xi }{k_z}{\rho _{xet}} {\bf {{\hat e}_z}} \nonumber\\
 &+&\frac{{i4\pi \omega }}{{{c^2}\left( {{k^2} - {{{\omega ^2}} \mathord{\left/
 {\vphantom {{{\omega ^2}} {{c^2}}}} \right.
 \kern-\nulldelimiterspace} {{c^2}}}} \right)}}\frac{1}{A}{J_z} {\bf {{\hat e}_z}},  \label{NL35} 
 \end{eqnarray}
 and
\begin{eqnarray}
{\bf h}\left( {\omega ,{\bf k}} \right) &=& \frac{{i4\pi }}{{c\left( {{{\bf k}^2} - {{{\omega ^2}} \mathord{\left/
 {\vphantom {{{\omega ^2}} {{c^2}}}} \right.
 \kern-\nulldelimiterspace} {{c^2}}}} \right)}}{k_y}\,{J_z}\,{\bf {\hat e_x}} \nonumber\\
 &-& \frac{{i4\pi }}{{c\left( {{{\bf k}^2} - {{{\omega ^2}} \mathord{\left/
 {\vphantom {{{\omega ^2}} {{c^2}}}} \right.
 \kern-\nulldelimiterspace} {{c^2}}}} \right)}}{k_x}\,{J_z}\,{\bf {\hat e_y}} \nonumber\\
 &+& 0\,{\bf {\hat e_z}}. \label{NL40}
\end{eqnarray}

Following our earlier line of argument \cite{PGaete}, we are in a position to calculate ${\bf e}({\omega}, {\bf x})$ and ${\bf b}({\omega}, {\bf x})$. We also observe that ${\bf e}({\omega}, {\bf x})$ is given by
\begin{equation}
{\bf e}\left( {\omega ,{\bf x}} \right) = \int {\frac{{{d^3}{\bf k}}}{{{{\left( {2\pi } \right)}^3}}}} \,{e^{i{\bf k} \cdot {\bf x}}}\,{\bf e}\left( {\omega ,{\bf k}} \right). \label{NL45}
\end{equation}
Making use of this last relation, we employ cylindrical coordinates and exploit the axial symmetry of the problem under consideration \cite{PGaete}; we find that the electric field (\ref{NL35}) can be brought to the form
\begin{eqnarray}
{\bf e}\left( {\omega ,{\bf x}} \right) &=&  - i\frac{Q}{{\pi v\xi }}{e^{i\omega {z \mathord{\left/
 {\vphantom {z v}} \right.
 \kern-\nulldelimiterspace} v}}} \int_0^\infty  {d{k_T}\frac{{k_T^2}}{{\left( {k_T^2 - {\sigma ^2}} \right)}}} \nonumber\\
 &\times& \int_0^{2\pi } {d\alpha } \cos \alpha {e^{i{k_T}{x_T}\cos \alpha }}\pmb {\hat \rho}  \nonumber\\
 &-& i\frac{Q}{{\pi \xi }}{e^{i\omega {z \mathord{\left/
 {\vphantom {z v}} \right.
 \kern-\nulldelimiterspace} v}}}\int_0^\infty  {d{k_T}\frac{{k_T^2}}{{\left( {k_T^2 - {\sigma ^2}} \right)}}} \nonumber\\
 &\times& \int_0^{2\pi } {d\alpha } \sin \alpha {e^{i{k_T}{x_T}\cos \alpha }}\pmb {\hat \phi}  \nonumber\\
&+&i\frac{{Q\omega }}{{{c^2}\pi A}}{e^{i\omega {z \mathord{\left/
 {\vphantom {z v}} \right.
 \kern-\nulldelimiterspace} v}}}\int_0^\infty  {d{k_T}\frac{{{k_T}}}{{\left( {k_T^2 - {\varpi ^2}} \right)}}} \nonumber\\
 &\times&\int_0^{2\pi } {d\alpha } {e^{i{k_T}{x_T}\cos \alpha }}\pmb {{\hat e}_z}, \label{NL50}
\end{eqnarray}
where $\pmb {\hat \rho}$ and $\pmb {\hat \phi}$ are unit vectors normal and tangential to the cylindrical surface, respectively. While $\pmb {{\hat e}_z}$ is a unit vector along the $z$-direction. We also note that the subscript $T$ in $k_{T}$ indicates that it is transversal to the $z$-direction.

With the aid of the integrals: $\int_0^{2\pi } {d\theta } {e^{ix\cos \theta }}\cos \theta  = 2\pi i{J_1}\left( x \right)$, \\
$\int_0^{2\pi } {d\theta } {e^{ix\cos \theta }}\sin \theta  = 0$ and $\int_0^{2\pi } {d\theta } {e^{ix\cos \theta }} = 2\pi {J_0}\left( x \right)$, where $J_{0}(x)$ and $J_{1}(x)$ represent Bessel functions of the first kind, we can simplify  (\ref{NL50}) as
\begin{eqnarray}
{\bf e}\left( {\omega ,{\bf x}} \right) &=& \frac{{2Q}}{{\xi v}}{e^{i\omega {z \mathord{\left/
 {\vphantom {z v}} \right.
 \kern-\nulldelimiterspace} v}}}\int_0^\infty  {d{k_T}k_T^2} \frac{{{J_1}\left( {{k_T}{x_T}} \right)}}{{\left( {k_T^2 - {\sigma ^2}} \right)}} \pmb {\hat \rho} \nonumber\\
 &+& 0\,\pmb {\hat \phi} \nonumber\\
 &-& \frac{{i2Q\omega }}{{\xi {v^2}}}{e^{i\omega {z \mathord{\left/
 {\vphantom {z v}} \right.
 \kern-\nulldelimiterspace} v}}}\int_0^\infty  {d{k_T}{k_T}} \frac{{{J_0}\left( {{k_T}{x_T}} \right)}}{{\left( {k_T^2 - {\varpi ^2}} \right)}}\pmb {{\hat e}_z} \nonumber\\
&+& \frac{{i2Q\omega }}{{A{c^2}}}{e^{i\omega {z \mathord{\left/
 {\vphantom {z v}} \right.
 \kern-\nulldelimiterspace} v}}}\int_0^\infty  {d{k_T}{k_T}} \frac{{{J_0}\left( {{k_T}{x_T}} \right)}}{{\left( {k_T^2 - {\varpi ^2}} \right)}}\pmb {{\hat e}_z}. \nonumber\\
 \label{NL55}
\end{eqnarray}

Next, we also notice that, after integrating over $k_{T}$ and performing further simplifications, we find that (\ref{NL55}) becomes
\begin{eqnarray}
{\bf e}\left( {\omega ,{\bf x}} \right) &=&  - i\frac{{\pi Q}}{{\xi v}}{e^{i\omega {z \mathord{\left/
 {\vphantom {z v}} \right.
 \kern-\nulldelimiterspace} v}}}\sigma H_1^{\left( 1 \right)}\left( {\sigma {\rho}} \right) \pmb{\hat \rho}  + 0\,\pmb {\hat \phi} \nonumber\\
&-& i\frac{{\pi Q}}{\xi }{e^{i\omega {z \mathord{\left/
 {\vphantom {z v}} \right.
 \kern-\nulldelimiterspace} v}}}\omega \left( {\frac{1}{{{v^2}}} - \frac{{{\xi  \mathord{\left/
 {\vphantom {\xi  A}} \right.
 \kern-\nulldelimiterspace} A}}}{{{c^2}}}} \right)H_0^{\left( 1 \right)}\left( {\varpi {\rho}} \right)
\pmb {{\hat e}_z}, \nonumber\\
\label{NL60}
\end{eqnarray}
where ${\sigma ^2} = {{{\omega ^2}} \mathord{\left/ {\vphantom {{{\omega ^2}} {{c^2}}}} \right.
 \kern-\nulldelimiterspace} {{c^2}}}$ and ${\varpi ^2} = \frac{\xi }{A}{{{\omega ^2}} \mathord{\left/
 {\vphantom {{{\omega ^2}} {{c^2}}}} \right.\kern-\nulldelimiterspace} {{c^2}}}$. In the above, we have used $x_{T}=\rho$ (cylindrical coordinates). We also recall in passing that $H_0^{\left( 1 \right)}\left( x \right)$ and $H_1^{\left( 1 \right)}\left( x \right)$ are Hankel functions of the first class. As discussed in our previous work \cite{Gaete}, we explained how the Cherenkov angle arises in our framework. Specifically, we demonstrated that wave planes are radiated if the velocity of the charge is larger than the velocity of light in the medium.

We shall now calculate the magnetic field using the same method as before. We can, therefore, write
\begin{equation}
{\bf b}\left( {\omega ,{\bf x}} \right) = 0 \,\,\pmb {\hat \rho}  - i\frac{{\pi Q}}{{\xi c}}{e^{i\omega {z \mathord{\left/
 {\vphantom {z v}} \right.
 \kern-\nulldelimiterspace} v}}}\sigma H_1^{\left( 1 \right)}\left( {\sigma \rho } \right)\,\pmb {\hat \phi}  + 0\,\,\pmb {\hat e_z}. \label{NL65}
\end{equation}

With the aid of Equations (\ref{NL60}) and (\ref{NL65}), we will then calculate the radiated energy for the model under consideration. In such a case, we begin by recalling that the power density carried by the radiation fields across the surface $S$ that bounds volume $V$ is the real part of the time-averaged Poynting vector, that is,
\begin{equation}
{\bf S} = \frac{1}{2}{\mathop{\rm Re}\nolimits} \left( {{\bf e} \times {{\bf b}^ * }} \right). \label{NL70}
\end{equation}

From this expression, it follows that the power radiated through the surface $S$ \cite{Das} can be written as
\begin{equation}
{\cal E} = \int_{ - \infty }^\infty  {dt} \int\limits_S {d{\bf a} \cdot {\bf S}}. \label{NL75} 
\end{equation}

We can further observe that, by considering a cylinder of length $h$ and radius $\rho$, the total energy radiated through its surface reduces to
\begin{equation}
{\cal E} = \left( {2\pi \rho h} \right)\int_0^\infty  {d\omega } {S_\rho }\Theta \left( {v - \frac{c}{n}} \right). \label{NL80}
\end{equation}
It should be emphasized once again that the presence of the step function indicates that Cherenkov radiation is emitted if and only if the particle’s velocity exceeds the speed of light in the medium.

Now, making use of Equations (\ref{NL60}) and  (\ref{NL65}) in the radiation zone, we readily find that the power radiated per unit length (\ref{NL80}) is given by
\begin{eqnarray}
W \equiv \frac {{\cal E}}{h} &=& \frac{{2\pi {Q^2}}}{{{c^2}}}\frac{{n_ \bot ^2}}{{{\xi ^2}}}{\left( {1 - \frac{{{c^2}}}{{{v^2}}}} \right)^{{1 \mathord{\left/
 {\vphantom {1 4}} \right.
 \kern-\nulldelimiterspace} 4}}} \nonumber\\
&\times& \int_0^\infty  {d\omega }\, \omega {\left( {1 - \frac{{{c^2}}}{{n_ \bot ^2{v^2}}}} \right)^{{3 \mathord{\left/
 {\vphantom {3 4}} \right.
 \kern-\nulldelimiterspace} 4}}}{e^{i\left( {\varpi  - \sigma } \right)\rho }}. \label{NL85}
\end{eqnarray}
Thus, we have obtained an expression similar to that derived in the theory of Cherenkov radiation.

As noted in \cite{inversa}, the electromagnetic vacuum in inverse electrodynamics behaves as a birefringent medium with two refractive indices, each determined by the polarization of the incident electromagnetic waves. In this case, the indices are given by
\begin{equation}
{{n}}_{\bot}^{2} = \frac{1}{\left({{1} - \frac{{{d}}_{1}}{{{c}}_{1}}{\bf {B}}_{0}^{2}}\right)} = \frac{{1} + \lambda\left({{1}{-}{2}\delta}\right){\left({\frac{{\Lambda}^{4}}{{\bf {B}}_{0}^{2}}}\right)}^{{2}\delta}}{{1} + \lambda\left({{1} - {2}\delta}\right)\left({{1} - {4}\delta}\right){\left({\frac{{\Lambda}^{4}}{{\bf {B}}_{0}^{2}}}\right)}^{{2}\delta}}, \label{NL90}
\end{equation}
and
\begin{equation}
{n_{\parallel}^{2} } = 1. \label{NL95}
\end{equation}
Accordingly, ${n_ \bot }$ is the only refractive index that appears in Eq. (\ref{NL85}).

It is worth noting that the new vacuum is analogous to the general case of nonlinear electrodynamics \cite{PGaete}, in which the polarizable medium is the $QED$ vacuum, composed of virtual electron-positron pairs. Cherenkov radiation corresponds to energy re-emitted by these excited particles; therefore, the $\omega$ integration in (\ref{NL85}) must have an upper bound. As argued in \cite{PGaete}, we take $2m$ to be the photon-frequency cutoff, corresponding to the energy required to create a pair.

We accordingly express the power radiated per unit length in the form
\begin{eqnarray}
W \equiv \frac {{\cal E}}{h} &=& \frac{{2\pi {Q^2}}}{{{c^2}}}\frac{{n_ \bot ^2}}{{{\xi ^2}}}{\left( {1 - \frac{{{c^2}}}{{{v^2}}}} \right)^{{1 \mathord{\left/
 {\vphantom {1 4}} \right.
 \kern-\nulldelimiterspace} 4}}} \nonumber\\
&\times& \int_0^\Gamma  {d\omega }\, \omega {\left( {1 - \frac{{{c^2}}}{{n_ \bot ^2{v^2}}}} \right)^{{3 \mathord{\left/
 {\vphantom {3 4}} \right.
 \kern-\nulldelimiterspace} 4}}}{e^{i\left( {\varpi  - \sigma } \right)\rho }}, \label{NL100}
\end{eqnarray}
where $\Gamma=2m$.

From this last equation it follows that
\begin{eqnarray}
W &=&\frac{{\sqrt 2 \pi {Q^2}}}{{{c^2}}}\frac{{|p{|^{{1 \mathord{\left/
 {\vphantom {1 2}} \right.
 \kern-\nulldelimiterspace} 2}}}{q^{{3 \mathord{\left/
 {\vphantom {3 2}} \right.
 \kern-\nulldelimiterspace} 2}}}}}{{{\xi ^2}}}\frac{{{c^2}}}{{{\rho ^2}}}\left( {\frac{{\left( {|p{|^2} - {q^2}} \right)}}{{{{\left( {|p{|^2} + {q^2}} \right)}^2}}}} \right) \nonumber\\
&\times&\left[ {1 - {e^{{\rho  \mathord{\left/
 {\vphantom {\rho  {c|p|\Gamma }}} \right.
 \kern-\nulldelimiterspace} {c|p|\Gamma }}}}\cos {\rho  \mathord{\left/
 {\vphantom {\rho  {cq\Gamma }}} \right.
 \kern-\nulldelimiterspace} {cq\Gamma }}} \right] \nonumber\\
 &+& \frac{{\sqrt 2 \pi {Q^2}}}{{{c^2}}}\frac{{|p{|^{{1 \mathord{\left/
 {\vphantom {1 2}} \right.
 \kern-\nulldelimiterspace} 2}}}{q^{{3 \mathord{\left/
 {\vphantom {3 2}} \right.
 \kern-\nulldelimiterspace} 2}}}}}{{{\xi ^2}}} \nonumber\\
&\times& \left\{ {\frac{c}{\rho }\Gamma \frac{q}{{\left( {|p{|^2} + {q^2}} \right)}}{e^{{\rho  \mathord{\left/
 {\vphantom {\rho  c}} \right.
 \kern-\nulldelimiterspace} c}|p|\Gamma }}\sin {\rho  \mathord{\left/
 {\vphantom {\rho  c}} \right.
 \kern-\nulldelimiterspace} c}q\Gamma } \right\}, \label{NL105}
\end{eqnarray}
where $|p| = |\sqrt {1 - \frac{{{c^2}}}{{{v^2}}}} |$ and $q = {n_ \bot }\sqrt {1 - \frac{{{c^2}}}{{n_ \bot ^2{v^2}}}} $.

As in our previous work \cite{PGaete2}, the expression above depends explicitly on $\rho$ (in cylindrical coordinates). However, the limit $\rho \to 0$ poses no difficulty because the preceding expression describes the far-field solution. Specifically, the Hankel functions have the following asymptotic forms in the radiation zone:
\begin{equation}
H_0^{\left( 1 \right)}\left( {\lambda \rho } \right) \approx \sqrt {\frac{2}{{\pi \lambda \rho }}} {e^{i\lambda \rho }}{e^{ - i{\pi  \mathord{\left/
 {\vphantom {\pi  4}} \right.
 \kern-\nulldelimiterspace} 4}}},  \label{NL110}
\end{equation}
and
\begin{equation}
H_1^{\left( 1 \right)}\left( {\lambda \rho } \right) \approx \sqrt {\frac{2}{{\pi \lambda \rho }}} {e^{i\lambda \rho }}{e^{ - i{{3\pi } \mathord{\left/
 {\vphantom {{3\pi } 4}} \right.
 \kern-\nulldelimiterspace} 4}}}.  \label{NL115}
\end{equation}
Finally, taking the limit as $\rho \to \infty$ presents no difficulties, since the oscillatory functions $\sin$ and $\cos$ in the average tend to zero as $\rho$ approaches infinity.

In summary, we have examined the physical consequences of the vacuum of inverse electrodynamics in an external magnetic field. This novel vacuum behaves like a medium with nontrivial refractive indices. Consequently, a charged particle moving through it may emit Cherenkov radiation if its velocity exceeds the speed of light in the medium. There is, however, another strand concerning the physical consequences of this new vacuum. Specifically, we consider its impact on the Casimir effect in a region where our model is present. We examine this aspect in what follows.

\section{Casimir effect}
\label{sec3}

As previously noted, we now examine the effects of nonlinearities on the Casimir effect in the model under consideration. It is important to emphasize that, in order to investigate the quantum properties of the electromagnetic field in the presence of external electric and magnetic fields, the $A_\mu$ field should be decomposed into a classical background $A_{0\mu}$ and a photonic field $a_\mu$, as in the preceding section. 

However, before proceeding with the determination of these effects, we first note that our Casimir setup consists of two conducting metal plates, each with an area $a^2$, separated by a distance $L$ (${{a}}\gg{{L}}$). As illustrated in the figure, the plates are located at $z=0$ and $z=L$, with their normal direction given by $\pmb {{\hat e}_z}$. 

\begin{figure}[h]
\begin{center}
\includegraphics[scale=0.44]{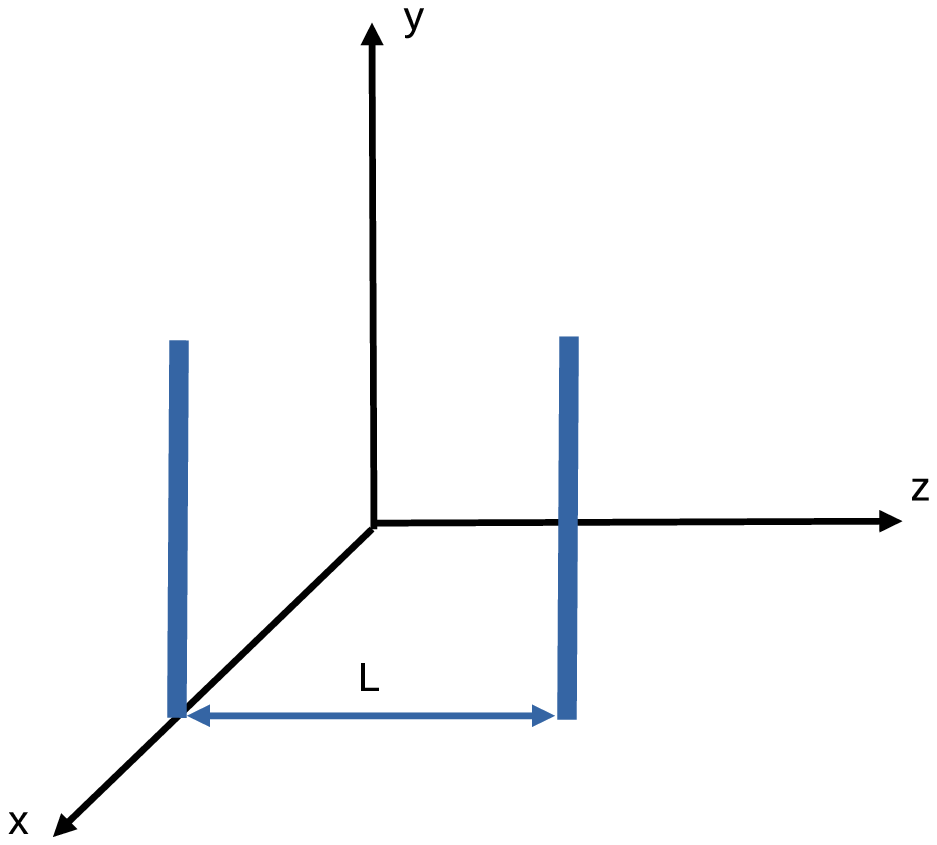}
\end{center}
\caption{\small Shape of the Casimir cavity.}
\label{fig1}
\end{figure}

Following our earlier procedure, we write the equation of motion directly, without sources; that is, 
\begin{equation}
\nabla\times{\bf {h}} = \frac{1}{{c}}\frac{\partial{\bf {d}}}{\partial{{t}}}.  \label{NL120}
\end{equation}
As we are interested in the electromagnetic field modes between the plates, we express the magnetic modes in this region as follows \cite{Sorge, Escobar}:
\begin{equation}
{\bf {h}}\left({\bf {x},\mathrm{t}}\right) = {\bf {f}}{(}{{z}}{)}{{e}}^{{{i}}\left({{{k}}_{{x}}{{x}} + {{k}}_{{y}}{{y}} - \omega{{t}}}\right)}, \label{NL125}
\end{equation}
subject to the boundary conditions at the plates. In fact, when we use eq. (\ref{NL125}) in eq. (\ref{NL120}), we obtain that
\begin{eqnarray}
\left({{{ik}}_{{y}}{{f}}_{{z}} - \frac{\partial{{f}}_{{y}}}{\partial{{z}}}}\right){{e}}^{{{i}}\left({{{k}}_{{x}}{{x}} + {{k}}_{{y}}{{y}} - \omega{{t}}}\right)} = \frac{1}{{c}}\frac{{d}}{{dt}}{{d}}_{{x}}, \nonumber\\
\left({{{ik}}_{{x}}{{f}}_{{z}} - \frac{\partial{{f}}_{{x}}}{\partial{{z}}}}\right){{e}}^{{{i}}\left({{{k}}_{{x}}{{x}} + {{k}}_{{y}}{{y}} - \omega{{t}}}\right)} = \frac{1}{{c}}\frac{{d}}{{dt}}{{d}}_{{y}}, \nonumber\\
\left({{{ik}}_{{x}}{{f}}_{{y}} - {{i}}{{k}}_{{y}}{{f}}_{{x}}}\right){{e}}^{{{i}}\left({{{k}}_{{x}}{{x}} + {{k}}_{{y}}{{y}}{-}\omega{{t}}}\right)} = \frac{1}{{c}}\frac{{d}}{{dt}}{{d}}_{{z}}. \label{NL130}
\end{eqnarray}
However, regarding the boundary condition ${{\bf n}}\times{{\bf e}} = 0$, which in this case is given by  $\pmb {{\hat e}_z}\times{{\bf e}} = 0$ at $z=0, L$, we find that $d_y=0$ and $d_x=0$. Making use of this result, we find that eq. (\ref{NL130}) reduces to
\begin{eqnarray}
\left({{{ik}}_{{y}}{{f}}_{{z}} - \frac{\partial{{f}}_{{y}}}{\partial{{z}}}}\right){{e}}^{{{i}}
\left({{{k}}_{{x}}{{x}} + {{k}}_{{y}}{{y}} - \omega{{t}}}\right)} = 0, \nonumber\\
\left({{{ik}}_{{x}}{{f}}_{{z}} - \frac{\partial{{f}}_{{x}}}{\partial{{z}}}}\right){{e}}^{{{i}}\left({{{k}}_{{x}}{{x}} + {{k}}_{{y}}{{y}} - \omega{{t}}}\right)} = 0. \label{NL135}
\end{eqnarray}

Now, making use of the boundary condition ${\bf {n}}\cdot{\bf {b}} = 0$, which in this case is given by ${\pmb {{\hat e}_z}\cdot{\bf {b}} }= 0$ at $z=0, L$, we have that
${{b}}_{{z}} = 0$, which implies ${{h}}_{{z}} = 0$, or, in other words, ${{f}}_{{z}} = 0$. 
Using this in eq. (\ref{NL135}), we can, therefore, write
\begin{equation}
\frac{\partial{{f}}_{{x}}}{\partial{{z}}} = 0,\,\, \frac{\partial{{f}}_{{y}}}{\partial{{z}}} = 0,\,\,{{f}}_{{z}} = 0. \label{NL140}
\end{equation}

These equations yield the familiar profile of standing magnetic modes, namely,
\begin{eqnarray}
{{h}}_{{x}} = {{h}}_{0 {x}}\cos\left({\frac{{{n}}\pi{{z}}}{{L}}}\right){{e}}^{{{i}}\left({{{k}}_{{x}}{{x}} + {{k}}_{{y}}{{y}} - \omega{{t}}}\right)}, \nonumber\\
{{h}}_{{y}} = {{h}}_{0 {y}}\cos\left({\frac{{{n}}\pi{{z}}}{{L}}}\right){{e}}^{{{i}}\left({{{k}}_{{x}}{{x}} + {{k}}_{{y}}{{y}} - \omega{{t}}}\right)}, \nonumber\\
{{h}}_{{z}} = {{h}}_{0 {z}}\sin\left({\frac{{{n}}\pi{{z}}}{{L}}}\right){{e}}^{{{i}}\left({{{k}}_{{x}}{{x}} + {{k}}_{{y}}{{y}} - \omega{{t}}}\right)}. \label{NL145}
\end{eqnarray}

At this stage, it is important to examine another aspect of the vacuum’s electromagnetic properties. Specifically, we must understand how the parameters and external fields associated with nonlinear electrodynamics affect the Casimir energy. To address this issue adequately, we must examine the dispersion relations (DRs) of an electromagnetic wave propagating in an external electromagnetic background. Using Eq. (\ref{NL11}) we obtain the following equation
\begin{equation}
{\cal M}\,{\bf h}_0 = 0, \label{NL150}
\end{equation}
where the matrix $\cal M$ is diagonal, with nonzero elements given by
\begin{equation}
{{\cal M}_{11}} = \left( {k_ \bot ^2 + \frac{{{n^2}{\pi ^2}}}{{{L^2}}}} \right) - \frac{{{\omega ^2}}}{{{c^2}}},\label{NL155a} 
\end{equation}
\begin{equation}
{{\cal M}_{22}} = \left( {k_ \bot ^2 + \frac{{{n^2}{\pi ^2}}}{{{L^2}}}} \right) - \frac{{{\omega ^2}}}{{{c^2}}},\label{NL155b} 
\end{equation}
and
\begin{equation}
{{\cal M}_{33}} = \left( {k_ \bot ^2 + \frac{{{n^2}{\pi ^2}}}{{{L^2}}}} \right) - \frac{1}{{\left( {1 - \frac{{{d_1}}}{{{c_1}}}{\bf B}_0^2} \right)}}\frac{{{\omega ^2}}}{{{c^2}}}. \label{NL155c}
\end{equation}

As is well known, equation (\ref{NL150}) has nontrivial solutions when the determinant of matrix $M$ ($det {\cal M}$) is zero. From this last expression, we readily deduce that
\begin{equation}
{\omega}_{1}\left({{\bf k}}\right) = {{c}}\,\sqrt{{\bf {k}}_{\bot}^{2}{+}\frac{{{n}}^{2}{\pi}^{2}}{{{L}}^{2}}}, \label{NL160}
\end{equation}
and
\begin{eqnarray}
{\omega}_{2}\left({\bf {k}}\right) &=& \,\,{{c}}\,\sqrt{\left({{1} - \frac{{{d}}_{1}}{{{c}}_{1}}{\bf {B}}_{0}^{2}}\right)}\,\,\sqrt{{\bf {k}}_{\bot}^{2} +\frac{{{n}}^{2}{\pi}^{2}}{{{L}}^{2}}},\nonumber\\
&=& 
{c}\,\,\sqrt{\frac{{1} + \lambda\left({{1} - {2}\delta}\right)\left({{1} - {4}\delta}\right){\left({\frac{{\Lambda}^{4}}{{ {\bf B}}_{0}^{2}}}\right)}^{{2}\delta}}{{1} + \lambda\left({{1} - {2}\delta}\right){\left({\frac{{\Lambda}^{4}}{{ {\bf B}}_{0}^{2}}}\right)}^{{2}\delta}}} \nonumber\\
&\times&\sqrt{{{\bf k}}_{\bot}^{2} + \frac{{{n}}^{2}{\pi}^{2}}{{{L}}^{2}}}. \label{NL165}
\end{eqnarray}

We now examine the effects on the Casimir energy. Specifically, we calculate the zero-point energy both in the presence of the plates and in their absence within the three-dimensional volume ($a^2 L$). To this end, we follow the treatment presented in \cite{Thanu}. We omit the technical details here and refer readers to Ref. \cite{Thanu} for further information.

We begin by expressing the energy within the volume ($a^2 L$) in the absence of the plates as follows:
\begin{equation}
{{E}}_{0} = \int{\frac{{{a}}^{2}}{{\left({{2}\pi}\right)}^{2}}{{d}}^{2}{k}}\int_{0}^{\infty}{{dn}}\sqrt{{{k}}_{{x}}^{2} + {{k}}_{{y}}^{2} + {\left({\frac{{{n}}\pi}{{L}}}\right)}^{2}}.  \label{NL170}
\end{equation}
Next, using that ${{k}}_{\bot}^{2}\equiv{{k}}_{{x}}^{2} + {{k}}_{{y}}^{2} = \frac{{\pi}^{2}}{{{L}}^{2}}\mu$, the previous equation can be rewritten as
\begin{equation}
{{E}}_{0} = \frac{{\pi}^{2}{{a}}^{2}}{4{{L}}^{3}}\int_{0}^{\infty}{{d}}\mu \int_{0}^{\infty}{{dn}}\sqrt{\mu + {{n}}^{2}}. \label{NL175}
\end{equation}
In the presence of the plates, the integral over $n$ must be replaced by a sum over nonzero values of $n$. For $n=0$, the result is multiplied by $\mbox{\footnotesize $\frac{1}{2}$}$. Accordingly, we obtain
\begin{equation}
\frac{{{E}}_{1}}{{{a}}^{2}} = \frac{{\pi}^{2}}{4{{L}}^{3}}\left[{\mathop{\sum}\limits_{{{n}} = {1}}\limits^{\infty} {\int_0^{\infty}{{{d}}\mu}\sqrt{\mu + {{n}}^{2}} + \frac{1}{2} \int_0^{\infty}{{{d}}\mu}\sqrt{\mu}}}\right]. \label{NL180}
\end{equation}
By defining ${{f}}\left({{n}}\right) = \int_{0}^{\infty}{{{d}}\mu}\sqrt{\mu + {{n}}^{2}}$, we can express the difference between the zero-point energies with and without the plates as
\begin{equation}
\frac{4{{L}}^{3}}{{\pi}^{2}{{a}}^{2}}\left({{{E}}_{1} - {{E}}_{0}}\right) = \mathop{\sum}\limits_{{{n}} = {1}}\limits^{\infty}{{{f}}\left({{n}}\right)} + \frac{1}{2}{{f}}\left({0}\right) - \int_{0}^{\infty}{{dn}}{{f}}\left({{n}}\right). \label{NL185}
\end{equation}
As noted above, we skip the technical details and refer to \cite{Thanu} for them. The difference in energy per unit area turns out to be 
\begin{equation}
{\cal {E}}\equiv\frac{\Delta{{E}}}{{{a}}^{2}} = \frac{{\pi}^{2}}{4{{L}}^{3}}\left[{\frac{{{B}}_{4}}{6}}\right] = - \frac{72}{720{{L}}^{3}}.  \label{NL190}
\end{equation}
Finally, the force per unit area of the conducting plates is then
\begin{equation}
{{f}} = - \frac{\partial{\cal {E}}}{\partial{{L}}} = -\frac{{\pi}^{2}}{240{{L}}^{4}}. \label{NL195}
\end{equation}
However, in our case, we have two frequencies given by equations (\ref{NL160}) and (\ref{NL165}). Thus, considering the effect of the nonlinearities, the Casimir force is expressed as
\begin{equation}
{{f}} =  -\left({{1} + \sqrt{{1} - \frac{{{d}}_{1}}{{{c}}_{1}}{\bf {B}}_{0}^{2}}}\right)\frac{{\pi}^{2}}{240{{L}}^{4}}, \label{NL200}
\end{equation}
or more explicitly
\begin{equation}
f= -\left({{1}{+}\sqrt{\frac{{1} + \lambda\left({{1}{-}{2}\delta}\right)\left({{1} -{4}\delta}\right){\left({\frac{{\Lambda}^{4}}{{\bf {B}}_{0}^{2}}}\right)}^{{2}\delta}}{{1} +\lambda\left({{1} - {2}\delta}\right){\left({\frac{{\Lambda}^{4}}{{\bf {B}}_{0}^{2}}}\right)}^{{2}\delta}}}}\right)\frac{{\pi}^{2}}{240{{L}}^{4}}. \label{NL205}
\end{equation}

\section{Conclusions and Final Remarks}
\label{sec6}

In this contribution, we have investigated two different set-ups — electromagnetic/Cherenkov radiation and the Casimir effect — using the model presented in Ref.\cite{inversa}, known as Inverse Electrodynamics. In Sections II and III, we derived expressions for the energy loss per unit length (for Cherenkov radiation) and the force per unit area on a conducting plate (for the Casimir effect). In this concluding section, we comment on the dimensionless parameters $\lambda$ and $\delta$ in the model. In the Lagrangian density, Eq. (\ref{NL01}), $\Lambda$ serves as a scale in electromagnetic field space, indicating where nonlinear effects may arise. It is natural to choose this scale as the Schwinger critical magnetic field, $4.41 \times 10^9$ T. In energy terms, this corresponds to the threshold energy for producing a pair of photons from electron-positron annihilation, $2$ m.

Returning to Eq. (\ref{NL01}), we expect the term $\lambda {\left( {{{{\Lambda ^4}} \mathord{\left/{\vphantom {{{\Lambda ^4}} {2{\cal F}}}} \right.\kern-\nulldelimiterspace} {2{\cal F}}}} \right)^{2\delta }}$ to represent a small deviation from the Maxwellian regime. We take $\lambda$ to be positive and, in view of Eq. (\ref{NL90}) for the refractive index, impose an upper bound on $\delta$: choosing $\lambda$ positive and $\delta < {1 \mathord{\left/{\vphantom {1 4}} \right.\kern-\nulldelimiterspace} 4}$ ensures that the refractive index in Eq. (\ref{NL90}) is greater than $1$, a necessary condition for the Cherenkov effect. Since we have considered only external magnetic fields in both cases, it is also reasonable to take ${\bf B}_{0}$ to be a laboratory magnetic field. We therefore set it to $1$ T. By requiring that the term $\lambda {\left( {{{{\Lambda ^4}} \mathord{\left/
 {\vphantom {{{\Lambda ^4}} {2{\cal F}}}} \right.\kern-\nulldelimiterspace} {2{\cal F}}}} \right)^{2\delta }} \ll 1$ (so that the deviation from linearity remains small), we obtain an estimate for the upper bound on $\lambda$: $\lambda \ll 10^{ - 9}$. Under these conditions, Cherenkov radiation is produced, and Eq. (\ref{NL105}) gives the energy emitted per unit length. 

Considering the expression (\ref{NL165}) for the frequency $\omega_2({\bf k})$ and equation (\ref{NL205}) for the Casimir pressure, and assuming that $\lambda \ll {10^{ - 9}}$, we can readily verify that, to first order in the parameter $\lambda$, the deviation of the Casimir pressure from the Maxwellian limit is given by  
\begin{equation}
f = {f_{Maxwell}} + \left( {\frac{{{\pi ^2}}}{{120{L^4}}}} \right)\lambda \left( {1 - 2\delta } \right){\left( {\frac{{{\Lambda ^4}}}{{{\bf B}_0^2}}} \right)^{2\delta }}. \label{NL210}
\end{equation}
 
 In conclusion, we emphasize that our results are applicable only when the external magnetic field ${\bf B}_{0}$ is below the Schwinger critical value of approximately $10^{9}$ T. For higher values, the parameter limits we have established must be reassessed.

%
%\section{References}
%

\end{document}